\documentclass[%
 reprint,
superscriptaddress,
nofootinbib,
 amsmath,amssymb,
 aps,
]{revtex4-2}
\usepackage[english]{babel}
\usepackage{mathtools}
\usepackage{aps_macros}
\usepackage{pifont}
\usepackage{graphicx}
\usepackage{dcolumn}
\usepackage{bm}
\usepackage{hyperref}

\usepackage{subfigure}%
\usepackage{float}%
\hypersetup{
     colorlinks   = true,
     citecolor    = blue
}

\hypersetup{colorlinks=true, citecolor=blue, linkcolor = magenta}

\usepackage{orcidlink}

\newcommand{\sg}{\bar\sigma}
\newcommand{\eps}{\bar\epsilon}
\newcommand{\Pb}{\bar P}

\newcommand{\cV}{\mathcal{V}}
\newcommand{\cW}{\mathcal{W}}

\newcommand{\Yi}{(\sin\theta)^{-1}\partial_\theta Y}
\begin{document}

\preprint{APS/123-QED}

\title{Relativistic tidal properties of realistic anisotropic neutron stars}

\author{Jos\'e~F.~Rodr\'iguez-Ruiz \orcidlink{0000-0003-3627-5084}} 
\email{jrodriguez154@uan.edu.co}
\affiliation{Departamento de F\'isica, Universidad Antonio Nari\~no, Cra 3 Este \# 47A - 15, Bogot\'a Distrito Capital 110231, Colombia}

\author{L.~M.~Becerra \orcidlink{0000-0002-3262-5545}}
\email{laura.becerra@umayor.cl}
\affiliation{Centro Multidisciplinario de F\'isica, Vicerrector\'ia de Investigaci\'on, Universidad Mayor,  Santiago de Chile 8580745, Chile}
 
\author{E.~A.~Becerra-Vergara \orcidlink{0000-0003-4848-1483}}
\email{eduar.becerra@correo.uis.edu.co}
\affiliation{Grupo de Investigaci\'on en Relatividad y Gravitaci\'on, Escuela de F\'isica, Universidad Industrial de Santander A. A. 678, Bucaramanga 680002, Colombia}

\author{F.~D.~Lora-Clavijo \orcidlink{0000-0003-4613-2917}} 
\email{fadulora@uis.edu.co}
\affiliation{Grupo de Investigaci\'on en Relatividad y Gravitaci\'on, Escuela de F\'isica, Universidad Industrial de Santander A. A. 678, Bucaramanga 680002, Colombia}

\date{\today}

\begin{abstract}
We compute the relativistic tidal Love numbers of anisotropic neutron stars in General Relativity, using a self-consistent perturbation of the radial vector that defines the anisotropy. Its Lagrangian perturbation is determined by the metric perturbations and the fluid displacement, and is restricted to the plane spanned by the fluid four-velocity and the radial vector. We consider the Horvat and Bowers--Liang phenomenological anisotropy models and three equations of state (EOSs) with different particle compositions. Anisotropy has opposite effects on the two families of Love numbers: it slightly increases the magnetic ones and generally decreases the electric ones. In both cases the effect is small for the Horvat model and much stronger for the Bowers--Liang model, for which the maximum of the electric Love numbers also shifts toward larger compactness. The dimensionless tidal deformability $\bar{\Lambda}$ follows a nearly universal relation with compactness across the EOSs and anisotropy models, which we describe with a simple fit accurate to within a few percent for $0.1\lesssim\mathcal{C}\lesssim0.3$. Comparing with GW170817, we find that anisotropy can make stiffer EOSs compatible with the data, but it is degenerate with the EOS, so the event alone cannot constrain it. Finally, we compare our formalism with a previous one that assumes the closure $\delta k^\theta=0$. The two agree for weak anisotropy, but for strong anisotropy they differ in $\bar{\Lambda}$ by up to about $30\%$ for the Horvat model and by more than $60\%$ for the Bowers--Liang model. This difference is below the measurement error of LIGO O2 but, in principle, above that of the Einstein Telescope and Cosmic Explorer. Thus, closure choice is relevant for third-generation detectors.
\end{abstract}

\maketitle


\section{Introduction } 

The detection of gravitational waves from binary neutron star mergers by the LIGO-Virgo-KAGRA collaboration \cite{2017PhRvL.119p1101A,2017ApJ...848L..12A} has opened a new era of multimessenger astronomy \cite{2021ARA&A..59..155M}, offering an unprecedented probe into the state of matter at supranuclear densities \cite{2018PhRvL.121p1101A,2018PhRvL.120q2703A}. During the early stage of a compact binary inspiral, the external gravitational field of each companion induces a tidal deformation in its partner \cite{2008PhRvD..77b1502F,2008ApJ...677.1216H,2009PhRvD..80h4018B,2009PhRvD..80h4035D}. The magnitude of this response, quantified by the relativistic tidal Love numbers, leaves a measurable imprint on the gravitational wave phase evolution \cite{2008PhRvD..77b1502F,2011PhRvD..83h4051V,2014PhRvL.112j1101F}, directly constraining the equation of state (EOS) of dense nuclear matter \cite{2018PhRvL.121p1101A,2018PhRvL.120q2703A,2020GReGr..52..109C}.

While standard models of neutron stars typically assume an isotropic fluid pressure, realistic stellar interiors are expected to exhibit pressure anisotropy due to several physical processes at ultra-high densities. These include strong magnetic fields, superfluidity, pion or kaon condensations, and phase transitions to deconfined quark matter \cite{2012MNRAS.427.3406F,2015MNRAS.447.3278B,sokolov1980phase,1998NuPhB.531..478C,1975ARA&A..13..335C,2000PhR...328..237H,2019PhRvD.100j3006B}. Local anisotropy significantly alters the stellar structure, modifying the mass-radius profiles, maximum mass thresholds, and nonradial pulsation spectra \cite{2025PhRvD.111j3005B,2024PhRvD.109d3025B,2026PhRvD.113b3009B,2022MPLA...3750188P,2016CQGra..33i5005Y,2026PhRvD.114b4028R,2024PhRvD.110j3004B}. Consequently, incorporating pressure anisotropy into relativistic tidal deformation theory is crucial for accurately interpreting future precision gravitational-wave observations. 

The impact of pressure anisotropy on neutron star tidal properties has only recently begun to be explored, primarily through phenomenological anisotropy models. Early work by \citet{2019PhRvD..99j4002B} demonstrated that the presence of anisotropic pressure can substantially reduce the dimensionless tidal deformability, by as much as 23\% to 46\% for typical EOSs, potentially reviving EOS models previously excluded by GW170817 under the isotropic assumption.
Subsequent studies have computed the Love number $k_2$ and tidal deformability across a wider range of anisotropic configurations.
\citet{2022PhRvD.106j3518D} investigated the $I$-Love-$\mathcal{C}$ universal relations using the Bowers-Liang anisotropy model \cite{1974ApJ...188..657B} with 58 EOSs, finding that the relations weaken with increasing anisotropy and that the GW170817 tidal limit implies an anisotropy parameter less than one. 

More recent studies have extended these analyzes in several directions. Using a quasi-local anisotropy model, \citet{2024JCAP...03..054M} computed the dimensionless tidal deformability together with the moment of inertia and the $f$-mode frequency, and examined the $I$-$f$-$\mathcal{C}$ universal relations; they found that these relations remain approximately EOS-independent for a fixed anisotropy parameter, and used GW170817 and GW190814 data to set bounds on the $f$-mode frequency. \citet{2026PhRvD.113d3025G} focused specifically on the $\Lambda$-$f$ relation and showed that, although its slope depends on the degree of anisotropy, it stays nearly universal within a given anisotropy model; they then used this relation to place constraints on the anisotropy parameter from GW170817 and from simulated future detections. In a related line of work, \citet{2023PhRvD.107h3007D} studied the surface curvature of anisotropic stars and its universal relations with $\Lambda$ and $I$, deriving bounds from the GW170817 tidal deformability for several values of the Bowers--Liang parameter. Anisotropic tidal Love numbers have also been computed in modified gravity: \citet{2026IJMPD..3550100Y} obtained the magnetic and electric Love numbers for anisotropic stars in $f(R,T)$ gravity and compared the resulting mass--radius and tidal deformability curves with GW170817 and GW190814 constraints. These last works show that pressure anisotropy leaves a clear imprint on both the tidal response and the universal relations that link it to other stellar properties. However, they either adopt quasi-local anisotropy prescriptions or impose a fixed closure for the perturbation of the anisotropy vector, and none of them offers a systematic derivation of the magnetic and electric Love numbers in which that perturbation is treated self-consistently.

In this work, we compute the relativistic tidal Love numbers of anisotropic neutron stars in General Relativity. We derive the linearized equations for magnetic-type (axial) and electric-type (polar) static perturbations, and show how local pressure anisotropy modifies them relative to the isotropic case. A central ingredient of our approach is a self-consistent perturbation of the radial vector that defines the anisotropy: its Lagrangian perturbation is determined by the metric perturbations and the fluid displacement, and is restricted to the plane spanned by the fluid four-velocity and the radial vector \cite{2026PhRvD.114b4028R,2026arXiv260907878B}.
In the magnetic sector, this closure naturally selects the Static Branch over the Irrotational (steady-flow) one \cite{2018PhRvD..98l4023P}, yielding a decoupled linear differential equation for the metric perturbation $h_0(r)$. We also derive the static system of differential equations for polar metric and fluid perturbations under local anisotropy. We consider the Horvat and Bowers--Liang phenomenological anisotropy models, together with three EOSs with different particle compositions (SLy4, GM1Y6, and QHC21), and we restrict the anisotropy parameters to the physically well-behaved range $0 \le \lambda_{BL}, \lambda_H < 1$.  Along each stable stellar sequence, we numerically obtain both types of Love numbers and the dimensionless tidal deformability.

The remainder of this paper is organized as follows. In Sec.~\ref{sec:formalism} we present the general relativistic formalism for tidal deformations of anisotropic neutron stars, including the equilibrium configuration, the perturbed fluid and metric variables, the self-consistent perturbation of the unit radial spacelike vector, and the derivation of both the magnetic and electric tidal Love numbers.  In Sec.~\ref{sec:deformability} we compute the dimensionless tidal deformability and investigate its dependence on stellar compactness for the different EOSs and anisotropy models. We then confront our predictions with the observational constraints from GW170817 and compare our formalism with previous treatments based on the closure condition $\delta k^\theta=0$. In Sec.~\ref{sec:observational}, we discuss the observational implications of our results, assessing whether the differences arising from the choice of closure exceed the measurement errors of current and future gravitational-wave observatories.  Finally, in Sec.~\ref{sec:discussion} we summarize our findings and discuss their implications for future gravitational-wave observations. In Appendix~\ref{app:I} we collect the equations governing the static, spherically symmetric anisotropic background, while in Appendix~\ref{app:II} we present the full set of linearized perturbation equations, including the time-dependent nonradial oscillation equations. In Appendix~\ref{app:III} we provide the details of the Irrotational Branch of magnetic tidal deformations. Throughout this paper, we use geometrical units with $ c = G = 1 $, unless stated otherwise, and adopt the metric signature convention $(-, +, +, +)$.

\section{\label{sec:formalism} NS tidal love number } 

We adopt the general relativistic formalism for perturbations of anisotropic
fluid stars developed in \citet{2026PhRvD.114b4028R,2026arXiv260907878B}, and summarize here only the
elements needed for the present work.

\subsection{Unperturbed spherically symmetric configurations}

The equilibrium configuration is static and spherically symmetric, and is
described by the line element
\begin{equation}
ds^2 = -A(r)dt^2 + B(r)^{-1}dr^2 + r^2(d\theta^2 + \sin^2\theta\, d\phi^2),
\end{equation}
and is sourced by an anisotropic fluid with energy-momentum tensor
\begin{equation}
\bar{T}_{\alpha \beta} = (\bar{\epsilon} + \bar{P}_\perp) \bar{u}_\alpha \bar{u}_\beta
+ \bar{P}_\perp \bar{g}_{\alpha \beta} + (\bar{P} - \bar{P}_\perp) \bar{k}_\alpha \bar{k}_\beta ,
\end{equation}
where $\bar{\epsilon}$, $\bar{P}$ and $\bar{P}_\perp$ are the energy density and the
radial and tangential pressures, $\bar{u}^\alpha = \delta^\alpha_t/\sqrt{A}$ is the
fluid four-velocity, and $\bar{k}^\alpha = \sqrt{B} \delta^\alpha_r$ is the unit
radial spacelike vector, with $\bar{u}_\alpha \bar{k}^\alpha = 0$.

The equations governing the static, spherically symmetric anisotropic background are
given by Eqs.~\eqref{eq:da}--\eqref{eq:dP} in Appendix~\ref{app:I}. To close this
system, we supplement it with an equation of state (EOS) relating the radial pressure
to the energy density,  $\bar{P}=\bar{P}(\bar{\epsilon})$. We adopt the same three EOSs and numerical implementation used in \citet{2026PhRvD.114b4028R} and \citet{2026arXiv260907878B}: SLy4, GM1Y6, and QHC21, which describe nucleonic, hyperonic, and hybrid matter, respectively. All three are implemented using the Generalized Piecewise Polytropic (GPP) scheme of \citet{Boyle2020}.

To model the pressure anisotropy, $\bar{\sigma} \equiv \bar{P}-\bar{P}_\perp$, we consider two standard prescriptions: the Bowers-Liang \citep{1974ApJ...188..657B} and Horvat \citep{2011CQGra..28b5009H, PhysRevD.85.124023} models,
\begin{eqnarray}
\bar{\sigma}_{BL} &=& -\lambda_{BL} (\bar{\epsilon} + 3\bar{P})(\bar{\epsilon} + \bar{P}) \frac{r^2}{B} , \label{eq:sigma_BL}\\
\bar{\sigma}_H    &=&  -\lambda_H  \left(1-B\right) \bar{P} \, . \label{eq:Delta_p}
\end{eqnarray}
The dimensionless parameters $\lambda_{BL}$ and $\lambda_H$ control the strength of
the anisotropy. Following \citet{2025PhRvD.111j3005B}, we restrict both to the range
$0\leq\lambda_{BL},\lambda_H<1$, which ensures physically well-behaved stellar
configurations, with a monotonically decreasing radial pressure and finite radial and
tangential sound speeds at the center.

\subsection{Perturbed configuration}

We treat departures from equilibrium, $h_{\alpha\beta} = g_{\alpha\beta} - \bar{g}_{\alpha\beta}$,
at linear order and expand them in spherical harmonics $Y^{\ell m}(\theta,\phi)$,
which decouples the axial and polar sectors \citep{Regge:1957td}. We work in the
Regge-Wheeler gauge and, because the background is spherically symmetric,
restrict without loss of generality to axisymmetric ($m=0$) modes.

The fluid motion is described by a Lagrangian displacement $\xi^\alpha$, with
$\Delta = \delta + \mathcal{L}_\xi$.  In our model, each
fluid element carries its own pressure anisotropy. The associated preferred
direction has no independent dynamics: it is taken to be ``frozen'' into the
matter and is therefore Lie-dragged by $\xi^\alpha$ as the element moves. We
correspondingly restrict $\Delta k^\alpha$ to the plane spanned by $\bar{u}^\alpha$
and $\bar{k}^\alpha$. The perturbed vectors must also remain normalized and
mutually orthogonal, which implies
$\Delta(g_{\alpha\beta}u^\alpha u^\beta)
= \Delta(g_{\alpha\beta}k^\alpha k^\beta)
= \Delta(g_{\alpha\beta}u^\alpha k^\beta) = 0$.
These constraints lead to
\citep{2026PhRvD.114b4028R,2026arXiv260907878B}
\begin{align}
\Delta u^\alpha &= \tfrac{1}{2}\,\bar{u}^\alpha \bar{u}^\mu \bar{u}^\nu
\Delta g_{\mu\nu}, \label{eq:deltau} \\
\Delta k^\alpha &= \bar{u}^\mu \bar{k}^\nu \Delta g_{\mu\nu}\, \bar{u}^\alpha
- \tfrac{1}{2}\,\bar{k}^\mu \bar{k}^\nu \Delta g_{\mu\nu}\, \bar{k}^\alpha ,
\label{eq:deltak}
\end{align}
and the Eulerian variations are then obtained from
$\delta u^\alpha = \Delta u^\alpha - \mathcal{L}_\xi \bar{u}^\alpha$ and
$\delta k^\alpha = \Delta k^\alpha - \mathcal{L}_\xi \bar{k}^\alpha$.

%
%

Once the thermodynamic perturbations $\delta\epsilon$, $\delta P$ and
$\delta P_\perp$ are specified alongside the velocity-type variations above,
the evolution is dictated by the linearized Einstein equations,
\begin{equation}
\delta G_{\mu\nu} = 8\pi\, \delta T_{\mu\nu},
\end{equation}
supplemented by the perturbed local conservation of the energy-momentum tensor, 
\begin{equation}
\delta(\nabla_\alpha T^{\alpha\beta})=0.
\end{equation}
For completeness, the full set of equations governing the time-dependent nonradial oscillations
is given in Appendix~\ref{app:II}.

\subsection{Magnetic-type love number} \label{sec:magnetic-tidal}
In the isotropic case, the axial (magnetic) sector admits a Static and an Irrotational (steady-flow) branch \cite{2018PhRvD..98l4023P}; our closure naturally selects the former (Appendix \ref{app:III}). Accordingly,   all fields are assumed to be time independent. In this case, the perturbation of the four-velocity is zero, and the fluid is static with respect to the background. Upon substituting the spherically symmetric background solution, the field Eq.~\eqref{eqn:E03} becomes
%
%
\begin{equation}
B h_0'' -4\pi r(\bar{P}+\bar{\epsilon})h_0' -\left(N+ 2B\right)\frac{h_0}{r^2} = 0,
\label{eqn:h0}
\end{equation}
with 
\begin{equation}
N=(\ell-1)(\ell+2)+8\pi r^{2}\big(\bar{\epsilon}+\bar{P} - 2\bar{\sigma}\big). \nonumber
\end{equation}
 At the origin, the function $h_0$ behaves as $h_0\approx r^{\ell+1}$. The field equations \eqref{eqn:E02},  \eqref{eqn:E01} and \eqref{eqn:Uaxial} reduce to
\begin{equation}
h_1' + \frac{h_1}{2}\left(\frac{A'}{A}+\frac{B'}{B}\right)=0,\label{eqn:h1-1}
\end{equation}
\begin{equation}
h_1(\ell-1)(\ell+2)= 16\pi r^2 \sigma S,
\label{eqn:h1-2}
\end{equation}
\begin{equation}
(\sigma S)' = -\sigma S\left(\frac{2}{r} +\frac{A'}{2A}+\frac{B'}{2B}\right).
\label{eqn:X}
\end{equation}
Equations \eqref{eqn:h1-1}--\eqref{eqn:X} are not independent: using
Eq.~\eqref{eqn:h1-2} to eliminate $S$ from Eq.~\eqref{eqn:X} yields
Eq.~\eqref{eqn:h1-1}, which integrates directly to $h_1(r)=C/\sqrt{AB}$, with
$C$ a constant. Eq.~\eqref{eqn:h1-2} gives
$S = (\ell-1)(\ell+2)\,h_1/(16\pi r^2 \sigma)$, and  regularity of $S$ at the centre therefore requires $h_1 \to 0$ there ($\sigma = \mathcal{O}(r^2)$ near the centre). Since $h_1 = 0$ also holds in the exterior, where $\sigma = 0$, we conclude that $C = 0$. Hence $h_1 = 0$ and $X' = 0$. The only equation left to solve is therefore Eq.~\eqref{eqn:h0}, which, in the isotropic limit, agrees with the static case
of \citet{2018PhRvD..98l4023P}.

Outside the star, where $\bar{P}=\bar{P}_\perp=\bar{\epsilon}=0$, the background reduces to
the Schwarzschild vacuum solution, $A=B=1-2M/r$, with stellar mass
$M=[1-B(R)]R/2$. In this region, Eq.~\eqref{eqn:h0} becomes
 \begin{equation}
    h_0'' + \left[-\frac{4M}{r^2}+\frac{\ell(1+\ell)}{r}\right]\frac{h_0}{2M-r}=0,
 \end{equation}
with solution:
\begin{equation}
   h_0= \frac{2 r^{\ell+1}}{3(\ell-1)\ell}\left[d_1 F_1 - d_2 \left(\frac{2M}{r}\right)^{1+2\ell}F_2\right],
\end{equation}
where $F_1=F\left(-2-\ell,1-\ell;-2\ell,\frac{2M}{r} \right)$ and $F_2=F\left(\ell-1,2+\ell;2+2\ell;\frac{2M}{r}\right)$ , being $F$ the hypergeometric function. The exterior solution is the superposition of two independent pieces. The
first, proportional to $r^{\ell+1}F_1$, grows with radius and represents the
external gravitomagnetic tidal field applied to the star. The second,
proportional to $r^{-\ell}F_2$, decays with radius and represents the
gravitomagnetic response induced by the star itself.

\begin{figure}[h!]
    \centering
    \includegraphics[width=0.99\columnwidth]{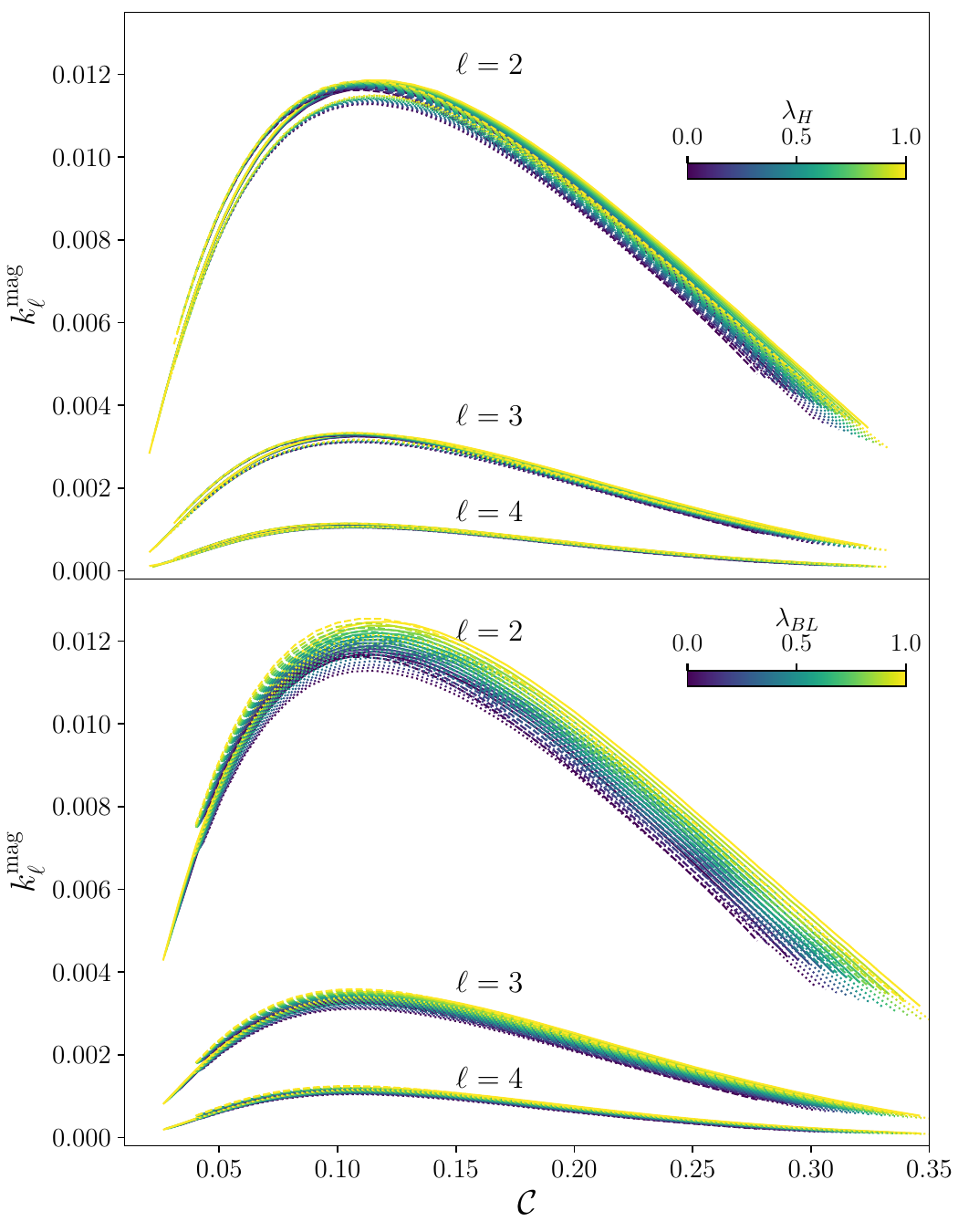}
    \caption{Magnetic tidal Love numbers $k_\ell^{\rm mag}$ for $\ell=2,3,4$ as a function of the stellar compactness $\mathcal{C}$ for the Horvat (upper panel) and the Bowers--Liang (bottom panel) anisotropy model. Solid, dashed, and dotted lines correspond to the QHC21, GM1Y6, and SLy4 EOSs, respectively. The color scale corresponds to the value of the anisotropic parameter.}
    \label{fig:Love_mag}
\end{figure}

Requiring the interior and exterior solutions to match at the stellar
surface fixes the ratio:
\begin{multline}
    b_\ell=\frac{d_2}{d_1}=\left(\frac{R}{2M}\right)^{2\ell+1}\frac{RF_1'-(\psi-\ell-1)F_1}{RF_2'-(\psi+\ell)F_2},
\end{multline}
where $\psi=R\,h_0'(R)/h_0(R)$ is evaluated from the interior solution and
the functions $F_{1,2}$ and their derivatives are evaluated at $r=R$. The
magnetic Love number is then given by \cite{2009PhRvD..80h4018B}
\begin{equation}
    k^{\rm mag}_\ell=\frac{\ell}{2(\ell+1)}\mathcal{C}^{2\ell}b_\ell\, ,
\end{equation}
with $\mathcal{C}=2M/R$ being the compactness of the star. 
Figure~\ref{fig:Love_mag} shows the magnetic Love number as a function of the
stellar compactness for the Horvat and Bowers--Liang anisotropy models and for
the three EOSs considered in this work. For each value of $\ell$, the magnetic Love number increases rapidly at low compactness, reaches a maximum at moderate compactness ($\mathcal{C}\approx 0.1$), and then decreases as the star becomes more compact.  The magnitude of the Love number decreases with increasing multipole, with the $\ell=2$ mode being the largest. In all cases, the magnetic Love number increases with the anisotropy strength, though the effect is small for the Horvat model and more pronounced for the Bowers--Liang model.

Finally, the magnetic Love numbers have little observational relevance for current and future gravitational-wave observatories. They are one order of magnitude smaller than the electric ones (see the next subsection), and gravitomagnetic tidal corrections enter the gravitational-wave phase at 6PN order \cite{Yagi:2013sva}. The same issue is present in the isotropic case, see e.g., \cite{2009PhRvD..80h4035D}. Unfortunately, anisotropy does not enhance the magnetic tidal Love numbers, which remain of the same order as in the isotropic case.

\subsection{Electric-type Love number}

Assuming that all fields are time independent, the conservation law of the
energy-momentum tensor yields two remaining equations,
Eqs.~\eqref{eq:TOVb} and~\eqref{eq:TOVc}. In writing them, the radial
derivative of $K$ has been eliminated using Eq.~\eqref{eq:EEc}:
\begin{multline}\label{eq:tidalpolar_a}
\frac{d \delta P}{dr} = -\frac{2\delta\sigma}{r}- \left( \delta P + \delta \epsilon + 2\bar{\sigma}H_0\right)\frac{A' }{2A}    \\
     + \left(\frac{\bar{P}+\bar{\epsilon}}{2}-\bar{\sigma}\right)\frac{dH_0}{dr} +\left(\frac{\ell(\ell+1)}{r} + 16\pi r\bar{\sigma}\right)\mathcal{Y},
\end{multline}
\begin{multline}\label{eq:tidalpolar_b}
    \frac{d \mathcal{Y}}{dr} = \frac{ \delta \sigma  - \delta P }{rB} + \left(\bar{P}+\bar{\epsilon}\right)\frac{H_0}{2rB} \\ - \left(1 + 2B + 4\pi r^2(\bar{P}-\bar{\epsilon})\right)\frac{\mathcal{Y}}{rB}, 
\end{multline}
with $\mathcal{Y}= r\bar{\sigma}V'$. Adding Eqs.~\eqref{eq:EEd} and~\eqref{eq:EEe} and eliminating the
radial derivatives of $K$ with Eq.~\eqref{eq:EEc} gives a second-order
equation for $H_0$:
\begin{multline}\label{eq:d2h0_polar}
    \frac{d^2 H_0}{dr^2}= -\frac{8\pi(\delta P+ \delta \epsilon)}{B}-\frac{1}{rB}\left(1+B+ 4\pi r^2(\bar{P}-\bar{\epsilon})\right)\frac{dH_0}{dr} \\+ \left[\frac{\ell(\ell+1)}{r^2B}+\left(\frac{A'}{A}\right)^2-\frac{16\pi (2\bar{P}+\bar{\epsilon}-\bar{\sigma})}{B}\right]H_0\\
    + 16\pi r\frac{d\mathcal{Y}}{dr} +16\pi \left[3 - \frac{4\pi r^2(\bar{P}+\bar{\epsilon})}{B}\right]\mathcal{Y}.
    \end{multline}
The Eulerian perturbation of the anisotropy is defined as:
\begin{equation}
    \delta \sigma = \left(\frac{\partial\bar{\sigma}}{\partial \mu}\right)B H_0+ \left(\frac{\partial\bar{\sigma}}{\partial \bar{P}}\right)\delta P\, ,
\end{equation}
with $\mu = 1-B$. Finally,  Eqs.~\eqref{eq:EEa} and~\eqref{eq:EEb}
yield $H_1 = 0$.

At the origin, the function behaves as:
\begin{align}
    H_0 &\approx \mathcal{H}_0 r^2+\mathcal{O}(r^4),\\
\delta P & \approx \frac{1}{2}\left(\bar{P}_c +\bar{\epsilon}_c\right)\mathcal{H}_0 r^2 +\mathcal{O}(r^4), \\
\mathcal{Y} &\approx  4\sigma_{22}r^2/(10+\ell+\ell^2 ).
\end{align}
with 
$$\sigma_{22}=\frac{1}{2}\left(\frac{\partial \bar{\sigma}}{\partial \mu}\right)_c \left(\bar{P}_c +\bar{\epsilon}_c\right)\mathcal{H}_0 + \left(\frac{\partial \bar{\sigma}}{\partial \bar{P}}\right)_c \mathcal{H}_0\, .$$
For the vacuum exterior of the star, Eq. \eqref{eq:d2h0_polar} becomes:
\begin{multline}
    \frac{d^2 H_0}{dr^2} +\frac{2\left(r-M\right)}{r^2-2Mr}\frac{dH_0}{dr}\\- \left[\frac{\ell(\ell+1)}{r(r-2M)}+\left(\frac{2M}{r(r-2M)}\right)^2\right]H_0=0,
\end{multline}
whose general solution is
\begin{equation}
    H_0 = c_1 \hat{P}^2_l\left(\frac{r}{M}-1\right) + c_2 \hat{Q}^2_l\left(\frac{r}{M}-1\right), 
\end{equation}
with $\hat{P}^2_l$ and $\hat{Q}^2_l$ the associated Legendre functions of first and second kind,  respectively, normalized at large
$r$ so that
\begin{equation}
\hat{P}^2_\ell\!\left(\frac{r}{M}-1\right) \to \left(\frac{r}{M}\right)^{\ell},
\qquad
\hat{Q}^2_\ell\!\left(\frac{r}{M}-1\right) \to \left(\frac{r}{M}\right)^{-(\ell+1)},
\end{equation}
when $r\to\infty$. That is, the standard functions $P^2_\ell$ and $Q^2_\ell$ are divided by the
constant coefficients of their leading asymptotic powers. With this choice,
$c_1$ and $c_2$ are directly the amplitudes of the applied tidal field and of
the induced response, and the exterior solution takes the Newtonian form
$H_0 \to c_1 (r/M)^{\ell}\left[1 + (c_2/c_1)(M/r)^{2\ell+1}\right]$ at large
$r$.

The constants $c_1$ and $c_2$ are fixed by requiring the continuity of $H_0$ and
$H_0'$ on the stellar surface. Defining
$\tilde{y} = R\,H_0'(R)/H_0(R)$, evaluated from the interior solution, this gives 
\begin{equation}
    a_\ell= \frac{c_2}{c_1}= -\frac{R\left(\hat{P}_\ell^2\right)'-\tilde{y}\hat{P}_\ell^2}{R\left(\hat{Q}_\ell^2\right)'-\tilde{y}\hat{Q}_\ell^2}.
\end{equation}
\begin{figure}[t]
    \centering
    \includegraphics[width=0.99\columnwidth]{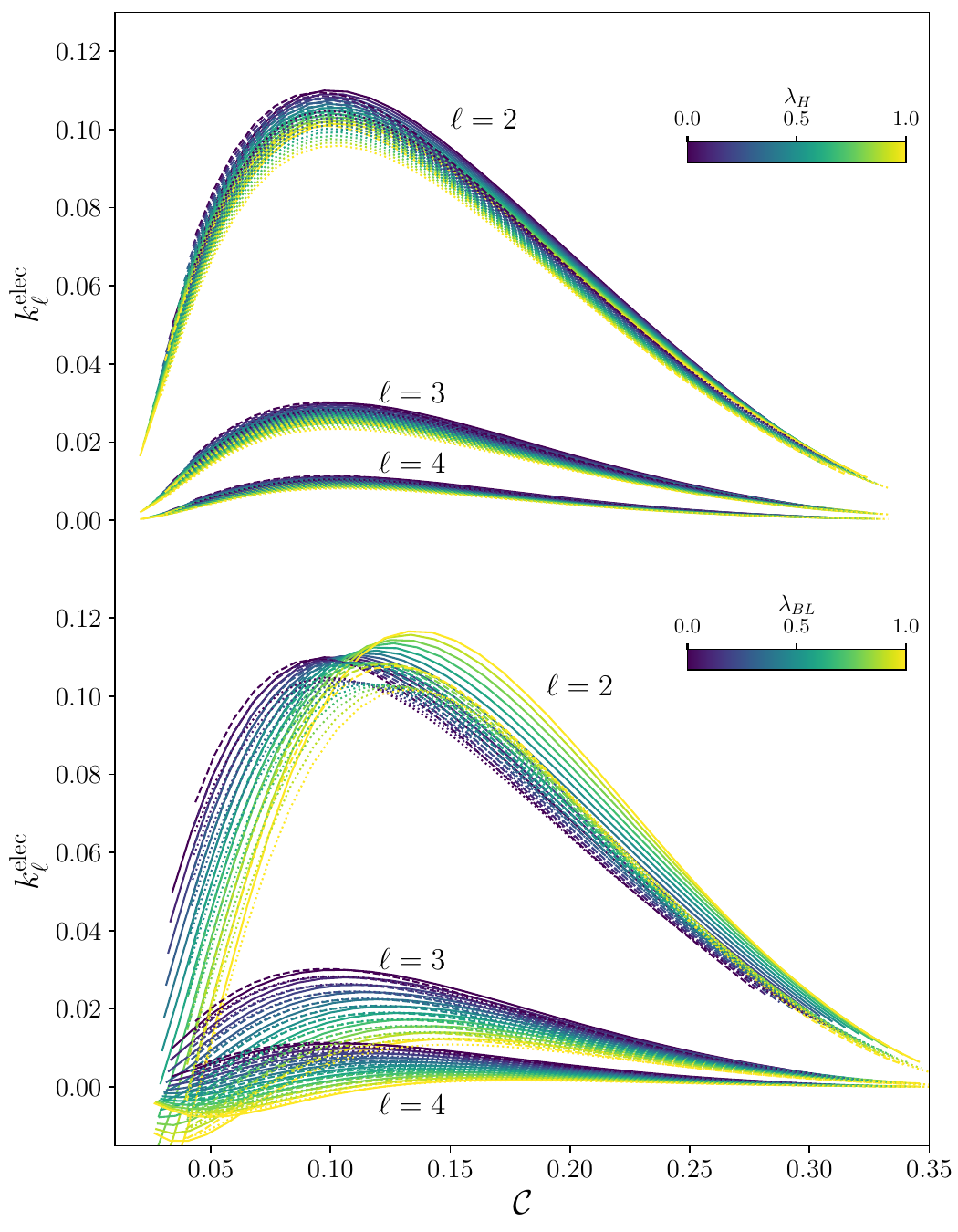}
    \caption{Same as Figure~\ref{fig:Love_mag} but for the electric Love number.}
    \label{fig:Love_polar}
    
\end{figure}
Then, the electric Love number is defined as \cite{2009PhRvD..80h4035D}: 
\begin{equation}
    k_\ell^{\rm elec}=\frac{1}{2}\mathcal{C}^{2\ell+1}a_\ell\, .
\end{equation}
Figure~\ref{fig:Love_polar} shows the electric Love number $k_\ell^{\rm elec}$ as a function of the stellar compactness $\mathcal{C}$ for the Horvat and Bowers--Liang anisotropy models and for the three EOSs. As in the magnetic case, for each $\ell$ the Love number rises rapidly at low compactness, reaches a maximum at $\mathcal{C}\approx 0.1$, and then decreases as the star becomes more compact. The electric Love numbers are about one order of magnitude larger than the magnetic ones. The dependence on anisotropy differs from the magnetic case. For the Horvat model, increasing $\lambda_H$ slightly decreases $k_\ell^{\rm elec}$ around the peak, and the curves converge at high compactness. For the Bowers--Liang model, the effect is much stronger: the position of the maximum shifts toward larger compactness as the anisotropy parameter increases, the curves spread widely for all multipoles, and the dependence on the EOS becomes more visible. For  $\lambda_{BL}>0.7$, $k_2^{\rm elec}$ even becomes slightly negative at low compactness, and for $\ell=3$ and $\ell=4$, negative values of the electric Love number arise even for smaller values of the anisotropy parameter.  We note that these negative values found for low compactness are not forbidden by general relativity. However, we do not regard such values as physically realistic for neutron stars, since they appear only in the extreme anisotropy regime of the Bowers--Liang model and at compactnesses well below those of observed neutron stars, and none of the standard microscopic sources of anisotropy is expected to produce a tidal response in opposite phase with the applied field.


\section{\label{sec:deformability}Tidal Deformability}

\begin{figure}
    \centering
    \includegraphics[width=0.99\columnwidth]{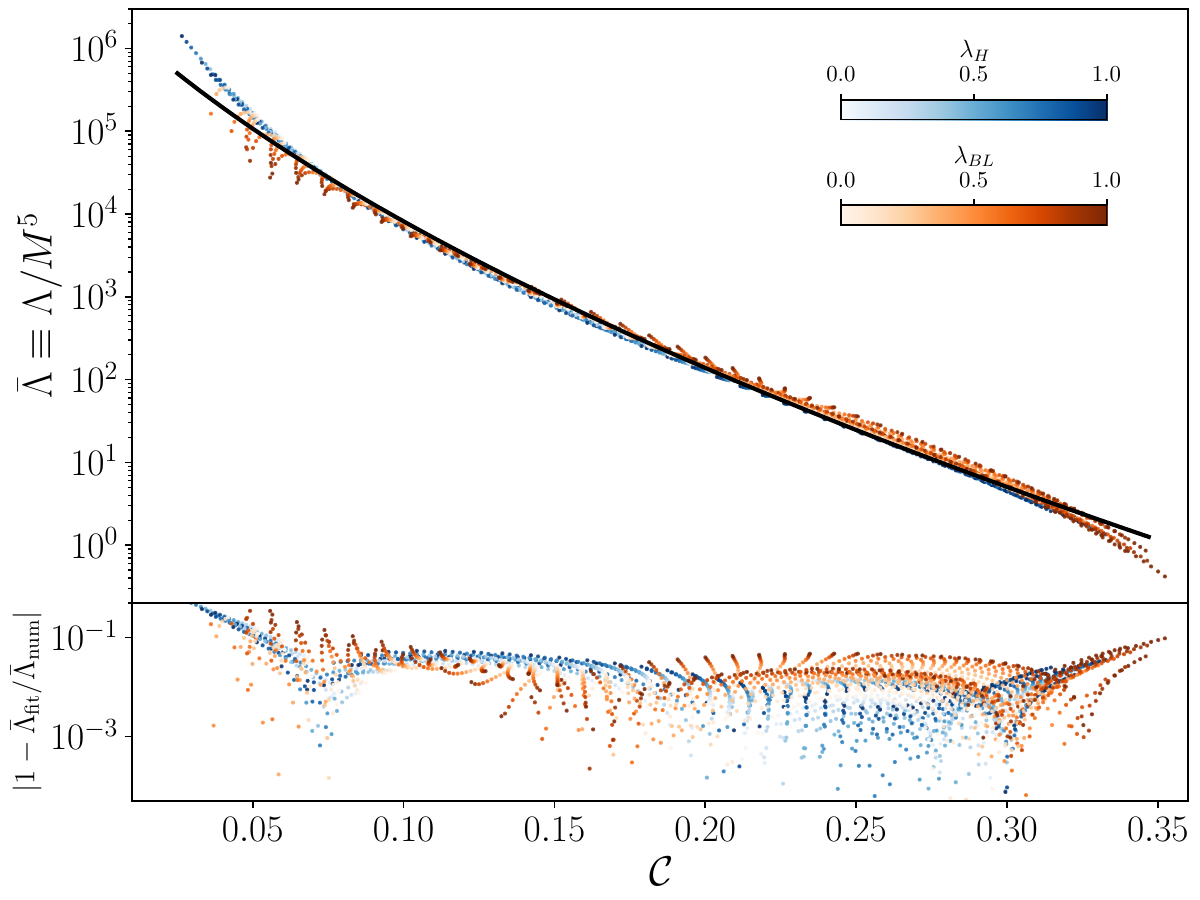}
    \caption{Dimensionless tidal deformability as a function of the stellar compactness $\mathcal{C}$ for the Horvat (blue color bar) and the Bowers--Liang (orange color bar) anisotropy models. The black solid line corresponds to the fit of Eq.~\ref{eq:fit_lambda}.  The bottom panel displays the fractional difference between the data and the fit. }
    \label{fig:Lambdabar}
\end{figure}

\begin{figure}
    \centering
    \includegraphics[width=0.99\columnwidth]{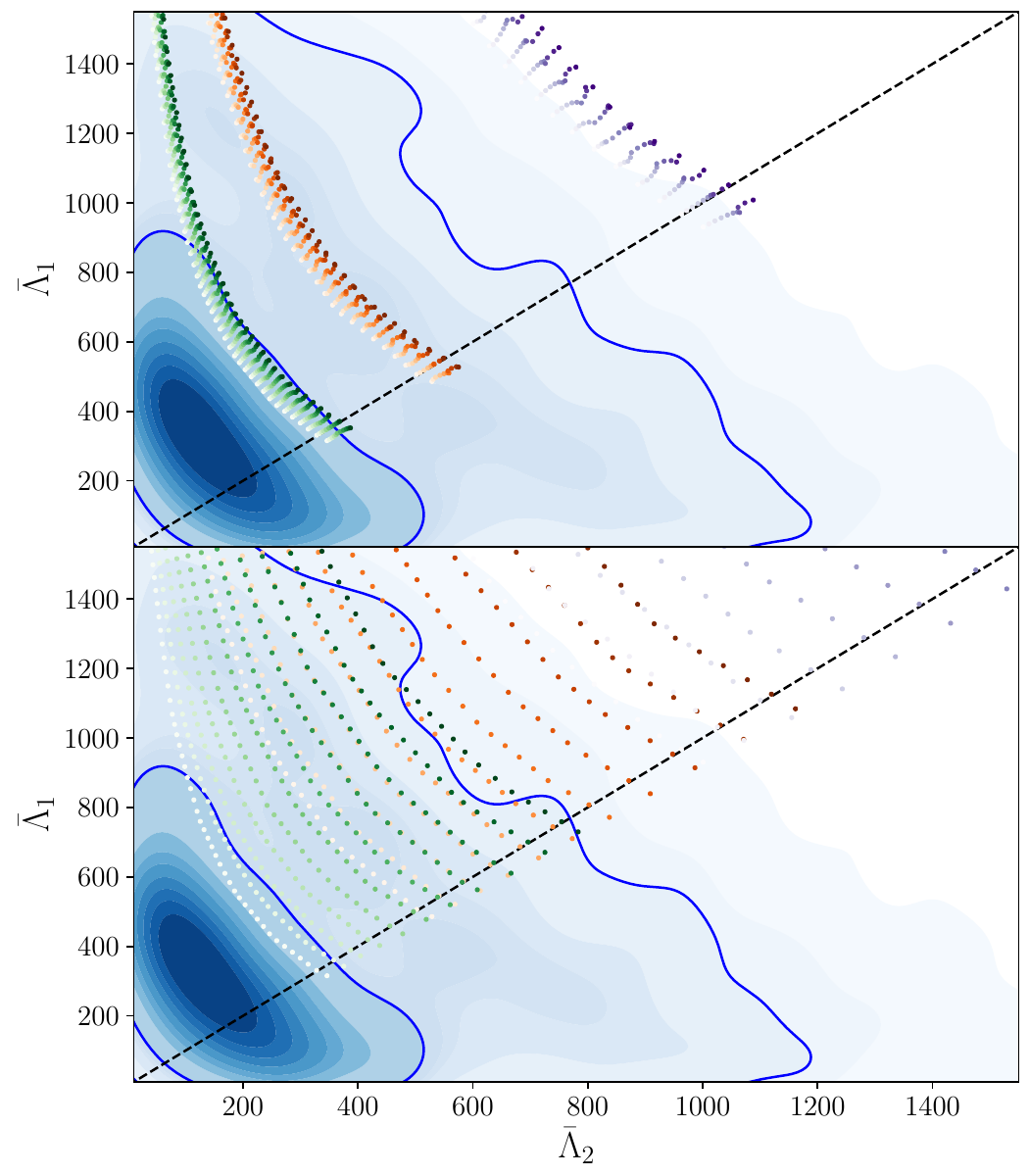}
    \caption{Posterior distribution of the tidal deformabilities of the two neutron stars in GW170817, $\bar{\Lambda}_1$ (primary) and $\bar{\Lambda}_2$ (secondary), from the low-spin PhenomPNRT analysis of \citet{2019PhRvX...9a1001A}. The blue contours enclose the 50\% and 90\% credible regions, and the shading shows the density in steps of increasing probability. The dashed line marks $\Lambda_1=\Lambda_2$. The dotted colored curves show the predictions of our models for a fixed source-frame chirp mass $\mathcal{M}=1.186\,M_\odot$ and mass ratios $0.7\le q\le 1$ for the Horvat (upper panel) and the Bowers-Liang (bottom panel) anisotropy models and the  QHC21 (orange), GM1Y6(purple), and SLy4 (green) EOSs. }
    \label{fig:Tidal_GW}
\end{figure}

The tidal deformability, $\Lambda$, quantifies a compact object's response to an external gravitational field. Focusing on the leading quadrupolar contribution ($\ell=2$), it relates the induced mass quadrupole moment to the applied electric-type tidal field through the Love number $k_2^{\rm elec}$:
\begin{equation}
    \Lambda = \frac{2}{3}k_2^{\rm elec}R^5.
\end{equation}
Figure~\ref{fig:Lambdabar} shows the dimensionless tidal deformability $\bar{\Lambda}\equiv \Lambda /M^5$ as a function of the stellar compactness $\mathcal{C}$ for the Horvat and Bowers--Liang anisotropy models and for the three EOSs considered in this work. In all cases, $\bar{\Lambda}$ decreases monotonically with compactness, spanning about six orders of magnitude, from $\bar{\Lambda}\sim 10^{6}$ at $\mathcal{C}\approx 0.03$ to $\bar{\Lambda}\sim 1$ at $\mathcal{C}\approx 0.35$. The data for all EOSs and for both anisotropy models collapse onto a nearly universal curve. Following \citet{2017PhR...681....1Y}, we fit the data with a relation of the form
\begin{equation}\label{eq:fit_lambda}
    \mathcal{C} = a_0 + a_1 \ln\bar{\Lambda} + a_2 \left(\ln\bar{\Lambda}\right)^2 ,
\end{equation}
with best-fit coefficients $a_0 = 0.35506 \pm 0.00023$, $a_1 = -0.03525 \pm 0.00009$, and $a_2 = (7.7021 \pm 0.0770)\times 10^{-4}$. The fit is shown as the solid black curve in Fig.~\ref{fig:Lambdabar}. The bottom panel displays the fractional difference between the data and the fit. The largest deviations occur for the highest anisotropy values in the Bowers--Liang model, but they remain below $10\%$. 

The gravitational-wave event GW170817 \citep{2017PhRvL.119p1101A} provides the first measurement of the tidal deformability of neutron stars. The properties of the source were inferred by matching the observed signal with a frequency-domain post-Newtonian waveform model that includes tidal interactions, spin-spin couplings and spin-orbit effects. The best-measured parameter is the chirp mass, $\mathcal{M} = (m_1 m_2)^{3/5}/(m_1+m_2)^{1/5} = m_1\, q^{3/5}/(1+q)^{1/5}$, with $q \equiv m_2/m_1$ the mass ratio, which was constrained to $\mathcal{M} = 1.188^{+0.004}_{-0.002}\,M_\odot$ at 90\% confidence, independently of the waveform model and priors adopted. Assuming low spins, as observed in Galactic binary neutron stars, the component masses lie in the ranges $m_1 \in (1.36, 1.60)\,M_\odot$ and $m_2 \in (1.17, 1.36)\,M_\odot$, with $q \in (0.7, 1.0)$, all at the 90\% level. The individual deformabilities $\Lambda_1$ and $\Lambda_2$ cannot be disentangled in the waveform. Instead, the observable is the effective (binary) tidal deformability $\tilde{\Lambda}$, a mass-weighted combination of the two:
\begin{equation}
    \tilde{\Lambda}= \frac{16}{13}\frac{(m_1+12m_2)m_1^4\bar{\Lambda}_1+(m_2+12m_1)m_2^4\bar{\Lambda}_2}{\left(m_1+m_2\right)^5}.
\end{equation}
The original analysis bounded it to $\tilde{\Lambda} \leq 800$ at the 90\% level \citep{2017PhRvL.119p1101A}, and the subsequent analysis tightened it to $\tilde{\Lambda} \leq 720$ \citep{2019PhRvX...9a1001A}. Figure~\ref{fig:Tidal_GW}  compares the tidal deformability of our models with the GW170817 posterior. For the Horvat model (top panel), the anisotropy shifts the curves only slightly, so the EOS, not the anisotropy, decides whether a model is compatible with the data: the SLy4 and QHC21 EOS lies within the 90\% region, and the GM1Y6 EOS is excluded for all anisotropy values considered. For the Bowers--Liang model (bottom panel), the anisotropy has a much larger effect, and each EOS covers a wide region of the $\bar{\Lambda}_1$-$\bar{\Lambda}_2$ plane. In this case, anisotropy can bring stiffer EOSs into the 90\% region, but it is degenerate with the EOS, since a soft EOS with strong anisotropy and a stiffer EOS with weak anisotropy give similar deformabilities. GW170817 alone therefore cannot separate the two effects.

\begin{figure}
    \centering
    \includegraphics[width=0.99\columnwidth]{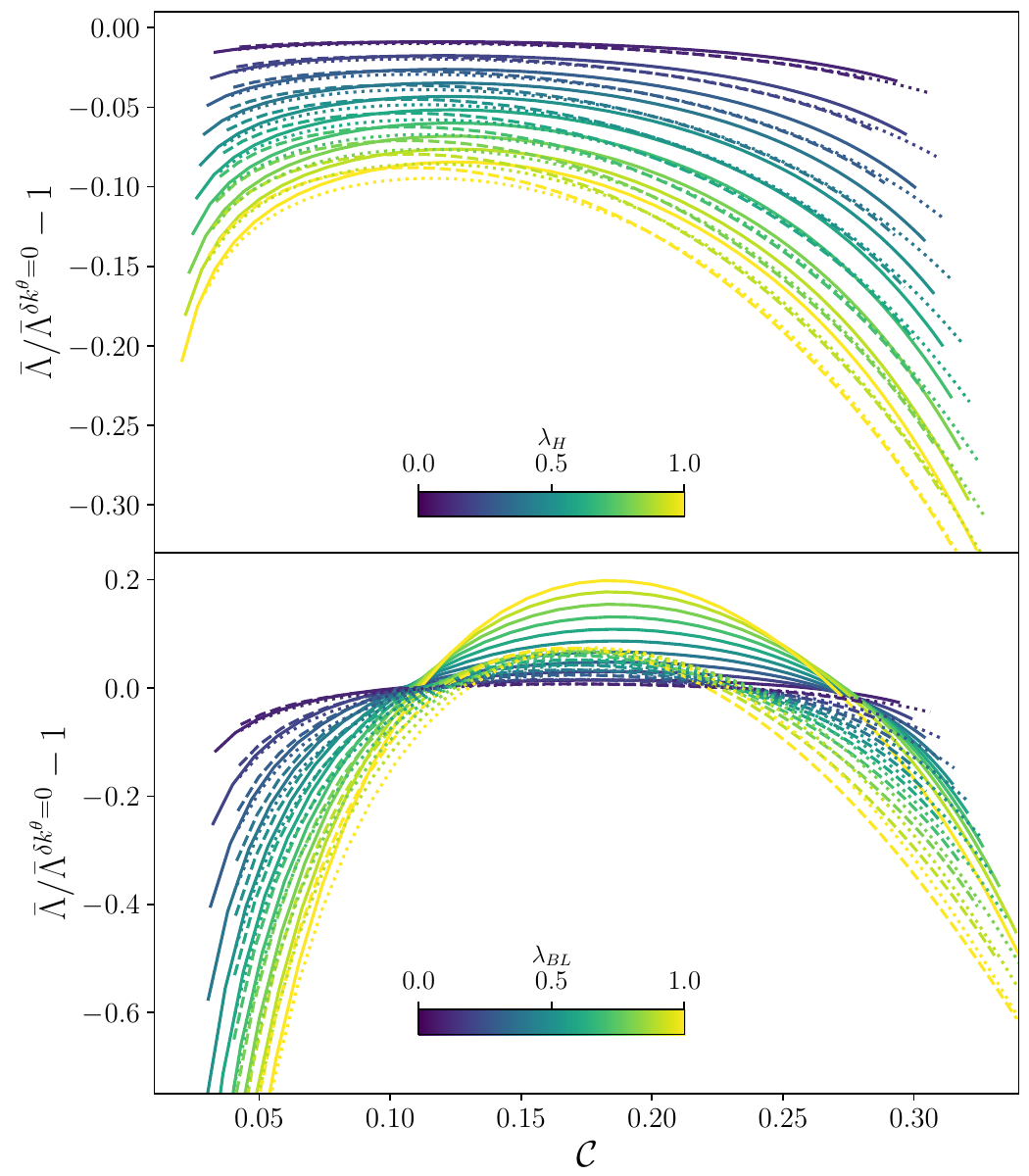}
    \caption{ Fractional difference between the dimensionless tidal deformability $\bar{\Lambda}$ computed with our formalism and the one obtained assuming $\delta k^\theta=0$, $\bar{\Lambda}^{\delta k^\theta=0}$, as a function of the stellar compactness $\mathcal{C}$ for the Horvat (top panel) and Bowers--Liang (bottom panel) anisotropy models. Solid, dashed, and dotted lines correspond to the QHC21, GM1Y6, and SLy4 EOSs, respectively. The color scale indicates the value of the anisotropy parameter. }
    \label{fig:Lambda_comp}
\end{figure}

\citet{2026PhRvD.113d3025G} also compute the tidal deformability of anisotropic neutron stars. Their perturbation formalism differs from ours in that they assume that the $\theta$-component of the Eulerian perturbation of the radial unit vector vanishes, $\delta k^\theta = 0$. In practice, Eqs.~\eqref{eq:tidalpolar_a}--\eqref{eq:d2h0_polar} reduce to theirs upon setting $\mathcal{Y}=0$ and $\mathcal{Y}'=0$. This choice imposes the following constraint on the Eulerian perturbation of the anisotropy:
\begin{equation}\label{eq:delta_simga}
    \delta\sigma = \delta P - \frac{\bar{P}+\bar{\epsilon}}{2}H_0 \, .
\end{equation}
In contrast, in our formalism, $\delta\sigma$ is determined by the adopted phenomenological anisotropy model. To compare both formalisms, Fig.~\ref{fig:Lambda_comp} shows the fractional difference between the dimensionless tidal deformability computed with our formalism, $\bar{\Lambda}$, and with the assumption $\delta k^\theta=0$, $\bar{\Lambda}^{\delta k^\theta=0}$, as a function of the stellar compactness for the Horvat and Bowers--Liang models and for the SLy4,  GM1Y6 and QHC21 EOSs. For the Horvat model, $\bar{\Lambda}^{\delta k^\theta=0}>\bar{\Lambda}$ for all compactnesses, and the difference grows with the anisotropy parameter, reaching about $30\%$ for $\lambda_H=1$ at high compactness. The dependence on the EOS is weak. For the Bowers--Liang model, $\bar{\Lambda}^{\delta k^\theta=0}>\bar{\Lambda}$ at low and high compactness, with differences of up to about $60\%$ at the extremes of the compactness range for $\lambda_{BL}=1$, whereas $\bar{\Lambda}^{\delta k^\theta=0}<\bar{\Lambda}$ at intermediate compactness. In this intermediate region the deviation reaches about $20\%$ for the QHC21 EOS at $\lambda_{BL}=1$, but only about $7\%$ for the other two EOSs.

Table~\ref{tab:Lamda_SLy} reports the values of the dimensionless tidal deformability for both anisotropy models and the SLy4 EOS. The comparison is performed for three values of the anisotropy parameter, $\lambda=0.3$, $0.6$ and $0.9$, and several central mass densities.

\begin{table*}[]
    \centering
   \begin{tabular}{c|c|cc|ccc||cc|ccc}  
   & & \multicolumn{5}{c}{Horvat model} & \multicolumn{5}{c}{Bowers-Liang model} \\ \hline
     & $ \log_{10}(\rho_c)$ & $M$ & $M/R$ & $\bar{\Lambda} (\delta k^\theta\neq  0)$ &$ \bar{\Lambda}(\delta k^\theta = 0)$&$\Delta\bar{\Lambda} $ & $M$ & $M/R$ & $\bar{\Lambda} (\delta k^\theta\neq  0)$ &$ \bar{\Lambda}(\delta k^\theta = 0)$&$\Delta\bar{\Lambda} $  \\
     &  & $M_\odot$ &  &  &  & & $M_\odot$ &  &  &  &   \\ \hline \hline
    &  $14.58$ & $0.34$ & $0.039$ & $397976.45$ & $415735.42$ & $17758.96$ & $0.371$  & $0.042$  &$235273.92$  & $317938.91$ &  $82664.99$     \\ 
    & $14.87$ & $1.17$ & $0.14$ &  $869.12$ & $897.23$ & $28.11$   & $1.23$ &$0.15$  & $790.41$ & $774.86$ & $-15.54$\\ 
    $\lambda = 0.3$ & $15.05$ & $ 1.79$ & $0.23$ & $45.46$ &  $48.09$ &$2.63$   & $1.85$ & $0.23$  &  $43.97$ &$43.95$ &$-0.02$ \\   
    & $15.17$ & $2.05$&  $0.28$ & $8.98$ & $9.85$ & $0.86$     & $2.11$  &$0.28$  & $8.60$ & $9.22$ &  $0.61$ \\ 
    & $15.27$ & $2.12$ & $0.31$ &  $3.36$ & $3.81$ & $0.45$     &$2.18$  & $0.31$  &  $3.07$ & $3.58$ & $0.51$ \\ \hline
    & $14.56$ & $0.31$ & $0.034$ & $579604.69$ & $637371.15$ & $57766.46$  & $0.37$ & $0.04$  & $140242.24$ &$353102.58$ & $212860.34$ \\ 
    & $14.85$ & $1.14$ & $0.14$ & $1044.06$ & $1111.02$ & $66.95$ & $1.27$ & $0.15$ &  $816.62$ & $784.02$ &$-32.59$ \\   
    $\lambda=0.6$ & $15.02$ & $1.82$ & $0.23$ & $42.33$ & $47.31$ & $4.97$ & $1.97$ & $0.24$  &  $37.55$ & $37.77$ & $0.22$ \\ 
    & $15.15$ & $2.12$ & $0.28$ & $7.03$ & $8.49$ & $1.46$  & $2.28$ & $0.29$ & $5.94$ & $7.13$ & $1.18$  \\ 
    & $15.24$ & $2.20$ & $0.31$ & $2.34$ & $3.05$ & $0.70$ &  $2.36$ & $0.38$ &  $1.71$ & $2.57$ & $0.85$  \\
   \hline
   & $14.53$ & $0.28$ & $0.030$ & $867827.84$ & $1016328.12$ &  $148500.28$  & $0.37$ & $0.039$ &  $-18860.52$ &$388815.23$ & $407675.75$ \\
   & $14.83$ & $1.09$ & $0.13$ & $1327.39$ & $1454.41$ & $127.02$ &  $1.32$& $0.15$  &  $837.59$ & $793.76$ & $-43.82$  \\ 
   $\lambda=0.9$  & $15.00$ & $1.85$ & $0.23 $ & $41.17$ & $48.48$ &$7.30$ & $2.11$ & $0.24$  &  $31.01$ & $32.37$ & $1.35$ \\ 
   & $15.12$ & $2.20$ & $0.29$ & $5.63$ & $7.52$ & $1.89$ & $2.47$ & $0.31$  & $3.62$ & $5.40$ & $1.78$  \\
 & $15.22$ & $2.29$& $0.32$ & $1.64$& $2.48$ & $0.83$ & $2.57$ & $0.34$ &  $0.72$ & $1.78$ & $1.06$  \\ \hline

    \end{tabular}
    \caption{ Comparison  of  the dimensionless tidal deformability $\bar{\Lambda}$ computed with our formalism and the one obtained assuming $\delta k^\theta=0$, $\bar{\Lambda}^{\delta k^\theta=0}$ for the SLy4 EOS.}
    \label{tab:Lamda_SLy}
\end{table*}

\section{\label{sec:observational} Observational perspectives}

We showed in the previous section that the tidal deformability of anisotropic NS  can be different when calculated with our prescription or with the usual one, see Figure~\ref{fig:Lambda_comp} and Table~\ref{tab:Lamda_SLy}. We briefly assess whether this difference can be observable by current and planned gravitational wave observatories.

The restricted Post-Newtonian (PN) waveform in the frequency domain is written as \cite{Maggiore:2007ulw, Blanchet:2013haa},
\begin{equation}
    \tilde{h}(f) = \mathcal{A}f^{-7/6}e^{i \Psi(f)},
\end{equation}
where the function $\Psi$ contains the PN corrections. The tidal contribution due to the interaction between two compact bodies starts at 5PN order, and up to the 6PN order is given by \cite{Favata:2013rwa}
\begin{equation}
    \Psi_{\rm tidal} = -\frac{117}{256 \nu}(\pi M f)^{5/3}\tilde{\Lambda}\left[1+\frac{3115}{1248}(\pi M f)^{2/3}\right],
\end{equation}
where $\nu = m_1m_2/M^2$ is the symmetric mass ratio and neglecting the $\delta \tilde{\Lambda}$ term. Thus, a difference in the tidal number induces a phase change that in principle, can be detectable.

As a first approximation, we will compare the measurement error in the parameter $\bar{\Lambda}$ with the difference between prescriptions. If the difference is less than the measurement error, we can say that it is not detectable.

The measurement error of the parameter $\theta^i$ can be obtained from the inverse of the Fisher matrix $(\Gamma^{-1})^{ij}$ as follows \cite{Poisson:1995ef, Favata:2013rwa}
\begin{equation}
    s_i = \langle(\Delta \theta^i)^2\rangle^{1/2}=\sqrt{(\Gamma^{-1})^{ii}}\label{eq:sigmaFisher}.
\end{equation}
For simplicity we assume equal-mass binaries, so $\tilde{\Lambda}=\bar{\Lambda}$ and the error can be compared with the difference between prescriptions shown in Tab. \ref{tab:Lamda_SLy}. We take into account the 6PN tidal correction in the templates and the point-particle phase up to 3.5PN, including the aligned-spin terms.

The Fisher matrix is given by
\begin{multline}
    \Gamma_{ij} = 4\,{\mathfrak Re}\left[\int_{f_{\rm low}}^{f_{\rm high}} \frac{\partial_i \tilde{h}\,\partial_j \tilde{h}^*}{S_n(f)}\,df\right]
    = \\4\mathcal{A}^2\int_{f_{\rm low}}^{f_{\rm high}} \frac{f^{-7/3}}{S_n(f)}\,\partial_i\Psi\,\partial_j\Psi\,df ,
\end{multline}
where $S_n(f)$ is the noise power spectral density of the detector. The second equality holds because, in the restricted waveform, only the phase depends on the parameters we are interested in; the amplitude $\mathcal{A}$ only fixes the signal-to-noise ratio (SNR),
\begin{equation}
   \rho^2 = 4\mathcal{A}^2\int f^{-7/3}/S_n\,df.
\end{equation}
We take $\theta^i=\{t_c,\phi_c,\ln\mathcal{M}_c,\nu,\chi_s,\tilde{\Lambda}\}$, i.e. the time and phase of coalescence, the chirp mass, the symmetric mass ratio, the effective aligned spin and the tidal deformability. For a network of detectors the Fisher matrices of each detector are simply added. Since neutron stars in binaries are expected to spin slowly, we add a Gaussian prior of width $s_{\chi}=0.05$ on the spin, $\Gamma_{\chi_s\chi_s}\to\Gamma_{\chi_s\chi_s}+1/s_\chi^2$ \cite{Poisson:1995ef}.

The simplest estimate ignores correlations and keeps only the tidal entry,
\begin{equation}
    s_{\tilde{\Lambda}} \geq \left[4\mathcal{A}^2\int_{f_{\rm low}}^{f_{\rm high}} \frac{f^{-7/3}}{S_n(f)}\left(\frac{\partial\Psi}{\partial\tilde{\Lambda}}\right)^2 df\right]^{-1/2},
\end{equation}
\begin{equation}
    \frac{\partial\Psi}{\partial\tilde{\Lambda}} = -\frac{117}{256 \nu}(\pi M f)^{5/3}\left[1+\frac{3115}{1248}(\pi M f)^{2/3}\right].
\end{equation}
Because $\partial\Psi/\partial\tilde{\Lambda}$ grows as $f^{5/3}$, the tidal information comes almost entirely from the last $\sim 60$ cycles, above $\sim 300$~Hz. In practice $\tilde{\Lambda}$ is correlated with the masses and the spin, which also enter the phase at high frequency, so the realistic error is obtained by inverting the full matrix.

For LIGO O2 we consider a GW170817-like system, i.e., $m_1=m_2=1.36\,M_\odot$, the O2 sensitivity curves of the two LIGO detectors and Virgo, $f_{\rm low}=23$~Hz, $f_{\rm high}=f_{\rm ISCO}=(6^{3/2}\pi M)^{-1}\simeq 1.6$~kHz, and the amplitude is normalized so that the SNR of the event is $\rho=32.4$. We take $\tilde\Lambda=300$ for the injected value; changing it by $100$ changes $s_{\tilde\Lambda}$ by $\simeq 6\%$ for O2 and by $\simeq 2\%$ for the third-generation detectors considered below. We obtain
\begin{align*}
    s_{\tilde{\Lambda}} &\simeq 27 \;\;(\text{no correlations}),\\
    s_{\tilde{\Lambda}} &\simeq 144 \;\;(\text{non-spinning}),\\
    s_{\tilde{\Lambda}} &\simeq 175 \;\;(\text{spin prior}).
\end{align*}
The last value is our reference. It is consistent with the GW170817 measurement, $\tilde\Lambda = 300^{+420}_{-230}$ (90\% highest-posterior-density interval, low-spin prior $|\chi|\le 0.05$) \cite{2019PhRvX...9a1001A}, which corresponds to a Gaussian $s_{\tilde\Lambda}\approx 200$. Changing the upper cutoff between $1$~kHz and $f_{\rm ISCO}$, or adding the higher tidal PN orders, moves the error within $s_{\tilde{\Lambda}}\approx 170$--$370$. For a typical O2 source at $40$~Mpc, averaged over sky position and orientation ($\rho\simeq 20$), the error grows to $s_{\tilde{\Lambda}}\simeq 250$. In comparison, the difference between prescriptions for SLy4 in the range $1.2$--$1.8\,M_\odot$ is $|\Delta\bar{\Lambda}|\lesssim 50$ (Table~\ref{tab:Lamda_SLy}), at least a factor of three below the most optimistic O2 error. The difference between prescriptions is therefore not detectable with LIGO O2.

Now, regarding third-generation detectors, such as the Einstein Telescope (ET) \cite{Punturo:2010zz,ET:2019dnz} and Cosmic Explorer (CE) \cite{Reitze:2019iox, Evans:2021gyd}, the sensitivity will be roughly an order of magnitude greater. We proceed as with the O2 calculation and use the same template and Fisher matrix, but we change the noise curves: ET-D \cite{Hild:2010id}, a triangle of three nested 10~km interferometers, and the 40~km CE curve of Ref.~\cite{LIGOScientific:2016wof}, both with $f_{\rm low}=5$~Hz. For ET+CE the Fisher matrices of the two observatories are added. Instead of fixing the SNR, the amplitude is now set by the distance to the source,
\begin{equation}
    \mathcal{A}=\sqrt{\frac{5}{24}}\,\pi^{-2/3}\,\frac{g\,\mathcal{M}_z^{5/6}}{d_L},
\end{equation}
where $d_L$ is the luminosity distance in flat $\Lambda$CDM, $\mathcal{M}_z=(1+z)\mathcal{M}_c$ is the redshifted chirp mass, and $g$ is the response averaged over sky position and orientation: $g=2/5$ for an L-shaped interferometer and $g=3/5$ for the full ET triangle. The masses entering $\Psi$ and $f_{\rm ISCO}$ are the redshifted ones, while $\tilde\Lambda$ is not redshifted. For a GW170817-like binary, at $d_L=40$~Mpc, the redshift does not appreciably change the result and is neglected. The errors are
\begin{align*}
    s_{\tilde\Lambda}&\simeq 7.0\;\;({\rm ET},\ \rho\simeq 745),\\
    s_{\tilde\Lambda}&\simeq 6.6\;\;({\rm CE},\ \rho\simeq 1480),\\
    s_{\tilde\Lambda}&\simeq 4.5\;\;({\rm ET+CE},\ \rho\simeq 1650),
\end{align*}
compared with $s_{\tilde\Lambda}\simeq 250$ for the same source, averaged over orientations, in O2. As for O2, correlations dominate: neglecting them would give $s_{\tilde\Lambda}\simeq 1.5$ for ET.

The two closure prescriptions are distinguishable at $3s$, $D\equiv|\Delta\tilde\Lambda|/s_{\tilde\Lambda}\geq 3$, where $\Delta\tilde\Lambda=\Delta\bar\Lambda$ for equal masses. This requires $|\Delta\bar\Lambda|\gtrsim 21$ (ET), $20$ (CE) and $14$ (ET+CE). For SLy4 at $1.36\,M_\odot$, $|\Delta\bar\Lambda|\simeq 50$ (Table~\ref{tab:Lamda_SLy}), which gives $D\simeq 7$, $7.5$ and $11$, respectively. A source as close as GW170817 is, however, rare: for a merger rate $\mathcal{R}=100\,{\rm Gpc^{-3}\,yr^{-1}}$, within the GWTC-4.0 range $8.8$--$250\,{\rm Gpc^{-3}\,yr^{-1}}$ \cite{LIGOScientific:2025pvj}, we expect one event within $40$~Mpc every $\sim 40$ years. Since $\Gamma\propto\mathcal{A}^2\propto d_L^{-2}$, the error grows linearly with distance, $s_{\tilde\Lambda}(d_L)=s_{\tilde\Lambda}(40\,{\rm Mpc})\,d_L/(40\,{\rm Mpc})$, and $D\geq 3$ is reached up to $d_{3s}\simeq 95$ (ET), $100$ (CE) and $150$~Mpc (ET+CE). The number of sources within this distance, $N\simeq\frac{4\pi}{3}d_{3s}^3\,\mathcal{R}$, is $\sim 0.4$--$1.4$ per year.

These numbers depend on the template. Including the 6.5PN, 7PN and 7.5PN tidal terms \cite{Henry:2020ski} and moving $f_{\rm high}$ between $1$~kHz and $f_{\rm ISCO}$ increases $s_{\tilde\Lambda}$ by up to a factor of two, but the conclusions do not change: for ET and CE at $40$~Mpc, $D\geq 3.4$ for every choice, while for O2 $D\lesssim 0.4$ even if the template is extended up to the merger frequency. Our comparison assumes that other systematic errors in $\tilde\Lambda$, such as those from truncating the PN series or neglecting spin or eccentricity in the template \cite{Favata:2013rwa}, are kept below the difference between closures.

We stress that the purpose of this estimate is to determine whether the theoretical ambiguity introduced by the choice of closure exceeds the measurement error, rather than to distinguish among particular anisotropic models. Since the closure acts only on the perturbations, at fixed EOS and $\lambda$ both closures describe the same background star, with the same mass and radius, and differ only in how the anisotropy responds to the tidal field. Measurements of the mass and radius, such as those of NICER, therefore cannot distinguish the closures, and the tidal deformability is the natural observable. Since the compactness is the same, the difference is entirely in the Love number, $\Delta k_2^{\rm elec}=\frac{3}{2}\mathcal{C}^5\,\Delta\bar\Lambda$. \emph{Our comparison thus isolates the effect of the closure and asks whether this theoretical ambiguity is larger than the measurement error.} The threshold $|\Delta\bar\Lambda|\gtrsim 3s_{\tilde\Lambda}$ is independent of the anisotropic model: O2 would need $|\Delta\bar\Lambda|\gtrsim 525$ at $1.36\,M_\odot$, more than $\bar\Lambda$ itself, while ET and CE need only $\gtrsim 14$--$21$ at $40$~Mpc. The choice of closure is thus irrelevant for O2, but for third-generation detectors the difference exceeds the measurement error.

\section{\label{sec:discussion} Discussion}

We have computed the electric and magnetic tidal Love numbers of anisotropic neutron stars for the Horvat and Bowers--Liang phenomenological anisotropy models, using three EOSs that describe stars with different particle compositions. Following Refs.~\cite{2026PhRvD.114b4028R,2026arXiv260907878B}, we close the system of perturbation equations by imposing Eq.~\eqref{eq:deltak}. This condition determines how the radial vector that defines the anisotropy axis responds to a perturbation: the vector must be Lie-dragged along with the perturbed fluid.

We derive the equations governing the tidal response as the time-independent limit of the perturbed field equations collected in Appendix~\ref{app:II}. In the isotropic case, the axial (magnetic) sector admits two branches. (i) The Static Branch is obtained by imposing time independence directly at the level of the perturbed equations, i.e., $\delta u^\varphi|_{\rm axial}=0$, which is the approach adopted here. (ii) The Irrotational Branch is obtained by enforcing the vanishing of $\delta u_\phi|_{\rm axial}=0$ before taking the time-independent limit, which permits a steady fluid flow (see, e.g., Ref.~\cite{2018PhRvD..98l4023P} and references therein). As shown in Appendix~\ref{app:III}, our closure, Eq.~\eqref{eq:deltak}, does not admit the Irrotational Branch and naturally selects the Static Branch.


For all multipoles, the electric and magnetic Love numbers share the same qualitative dependence on the compactness: they rise rapidly at low $\mathcal{C}$, reach a maximum at $\mathcal{C}\approx0.1$, and then decrease (Figs.~\ref{fig:Love_mag} and~\ref{fig:Love_polar}). The electric Love numbers are about one order of magnitude larger than the magnetic ones, and both decrease with increasing $\ell$, so the quadrupole $\ell=2$ dominates the tidal response. The effect of anisotropy, however, differs between the two families. It slightly increases the magnetic Love numbers, whereas it generally decreases the electric ones. For the Horvat model these changes are small, while for the Bowers--Liang model the effect is much stronger. For the electric Love numbers in the Bowers--Liang model, we also find slightly negative values of $k_\ell$ at low compactness when the anisotropy is sufficiently strong. We interpret this behaviour as an artifact of extrapolating the phenomenological Bowers--Liang prescription into the strong-anisotropy regime, rather than as a physical effect. In our formulation, the term $\partial_r(\bar{\sigma}\partial_r V)$ enters Eq.~\eqref{eq:TOVc}, with $V$ a dynamical variable; this term has the form of the spatial part of a shear-wave equation, with $\bar{\sigma}$ playing the role of an effective shear modulus. Since $\bar{\sigma}$ in the Bowers--Liang model scales as $r^2/B$, its contribution to the tidal response is enhanced at large radii, i.e., in the low-compactness regime where the negative values appear.

Despite these differences, the dimensionless tidal deformability $\bar{\Lambda}$ follows a nearly universal relation with the compactness, almost independent of the EOS and of the anisotropy model (Fig.~\ref{fig:Lambdabar}). A simple fit describes it to within a few percent for $0.1\lesssim\mathcal{C}\lesssim0.3$. The fit degrades at low compactness and for $\mathcal{C}\gtrsim0.3$. The scatter around the fit is larger for the Bowers--Liang model and grows with $\lambda_{BL}$. 

Comparing our results with the constraints from GW170817, we find that anisotropy can make stiffer EOSs compatible with the data (Fig.~\ref{fig:Tidal_GW}). However, this effect is degenerate with the EOS: a softer isotropic EOS and a stiffer anisotropic one can produce similar tidal deformabilities.  Consequently, one event alone cannot constrain the anisotropy, and independent information on the EOS or additional observations will be needed to break this degeneracy.

The response of the radial vector that defines the anisotropy axis to a perturbation can affect the stellar observables. We compare our results with the formalism of \citet{2026PhRvD.113d3025G}, which assumes that the $\theta$-component of the Eulerian perturbation of the radial unit vector vanishes, $\delta k^\theta = 0$. As shown in Fig.~\ref{fig:Lambda_comp}, the two approaches agree only in the weak-anisotropy limit. For the Horvat model, the assumption $\delta k^\theta=0$ always overestimates $\bar{\Lambda}$, by up to about $30\%$ for $\lambda_H = 1$. For the Bowers--Liang model, the difference is larger and changes sign: $\bar{\Lambda}^{\delta k^\theta=0}>\bar{\Lambda}$ at low and high compactness, by at least $60\%$ at the extremes of the range, whereas $\bar{\Lambda}^{\delta k^\theta=0}<\bar{\Lambda}$ at intermediate compactness. We also showed that the difference between the two closures lies below the LIGO O2 measurement error but above that of ET and CE. The choice of closure is therefore observationally relevant for third-generation detectors.



Our analysis relies on two phenomenological anisotropy models with a single parameter each, namely the Horvat and Bowers--Liang prescriptions, and on three EOSs covering nucleonic, hyperonic, and hybrid matter. A different functional form of the anisotropy could change the quantitative details of our results, and a model derived from microphysics would be needed to relate $\lambda_H$ and $\lambda_{BL}$ to the underlying physical processes. In addition, we have restricted the analysis to the static (zero-frequency) tidal response, leaving the dynamical response and its possible resonances for future work.

\begin{acknowledgments}
 J.F.R-R is supported by the Universidad Antonio Nari\~no under grant
VCTI 2232026. F.D.L-C is supported by the Vicerrectoría de Investigación y Extensión - Universidad Industrial de Santander.
\end{acknowledgments} 
\appendix
\section{Static Background Configuration}\label{app:I}

The structure equations governing the unperturbed static background configuration are
\begin{eqnarray}
    \frac{rA'}{A} &=& -1+\frac{1}{B}+ \frac{8\pi r^2 \bar{P} }{B}\, , \label{eq:da} \\
      r B' &=& 1-B-8\pi r^2\bar{\epsilon}\, , \label{eq:db}
\end{eqnarray}
while the TOV equation takes the form
\begin{equation}\label{eq:dP}
    \bar{P}'=-(\bar{P}+\bar{\epsilon})\frac{A'}{2A}-\frac{2\bar{\sigma}}{r}\, .
\end{equation}
To ensure regularity at the stellar center, all background quantities are expanded in power series about $r=0$:
\begin{align}
    A &\approx A_c + A_2r^2+ A_4r^4+\mathcal{O}(r^6),\\
B & \approx1 - \frac{8\pi\bar{\epsilon}_c}{3}r^2-\frac{8\pi\bar{\epsilon}_2}{5}r^4+\mathcal{O}(r^6),\\
\bar{P} & \approx  \bar{P}_c + \bar{P}_2r^2+\bar{P}_4r^4+\mathcal{O}(r^6),
\end{align}
where the subscript $c$ denotes quantities evaluated at the stellar center. The expansion coefficients satisfy
\begin{align}
    A_2 &= 4\pi\left(\bar{P}_c+\frac{\bar{\epsilon}_c}{3}\right),\\
    A_4 &= 2\pi A_c  \left[ \bar{P}_2 + \frac{\bar{\epsilon}_2}{5}  +  \left(\bar{P}_c + \bar{\epsilon}_c\right)A_2 \right],\\
   P_2 &=  -\frac{A_2}{2A_c}(\bar{P_c}+\bar{\epsilon}_c)-\bar{\sigma}_2,\\
   P_4 &= \frac{(\bar{P}_c+\bar{\epsilon}_c)}{2}\left(\frac{A_2^2}{2A_c^2} -\frac{A_4}{A_c}\right) -\frac{\bar{\sigma}_4}{2}-\frac{A_2}{4A_c}(\bar{P}_2+\bar{\epsilon}_2),\\
   \bar{\epsilon}_2 &= \bar{P}_2 \left(\frac{d\bar{\epsilon}}{d\bar{P}}\right)_c.
\end{align}

The anisotropy is likewise expanded around the stellar center as
\begin{equation}
    \bar{\sigma}\approx \bar{\sigma}_2 r^2 + \bar{\sigma}_4 r^4 +\mathcal{O}(r^6).
\end{equation}
For the Bowers--Liang anisotropy model, the leading coefficients are
\begin{align}
    \sigma_2^{BL}&=-\frac{\lambda_{BL}}{3}(\bar{P}_c+\bar{\epsilon}_c)\left(\bar{P}_c+\frac{\bar{\epsilon}_c}{3}\right), \\
    \sigma_4^{BL}&=-2\lambda_{BL}\left[\bar{\epsilon}_2\left(2\bar{P}_c+\bar{\epsilon}_c\right) +\bar{P}_2(3\bar{P}_c+2\bar{\epsilon}_c)+\right.\nonumber \\
    &\left.\frac{4\pi} {3}\bar{\epsilon}_c(\bar{P}_c+\bar{\epsilon}_c)(3\bar{P}_c+\bar{\epsilon}_c)\right].
\end{align}
For the Horvat anisotropy model, the corresponding coefficients are
\begin{align}
    \sigma_{2}^H&=-\lambda_H \left(\frac{ 8\pi\bar{\epsilon}_c}{3}\right)\bar{P}_c,\\
    \sigma_4^{H}&=-\lambda_H \left(\frac{ 8\pi\bar{\epsilon}_c}{3}\right)\bar{P}_c\left(\frac{1}{5}\frac{\bar{\epsilon}_2}{\bar{\epsilon}_c}+\frac{\bar{P}_2}{\bar{P}_c}\right).
\end{align}

\section{Time-dependent non-radial perturbation}\label{app:II}

Linear perturbations decouple into two independent sets according to their
parity, the axial (odd) and polar (even) sectors:
\begin{equation}
    h_{\alpha\beta} = \sum_{\ell=0}^{\infty}(h^{\ell }_{\alpha\beta})^{\rm axial} + (h^{\ell }_{\alpha\beta})^{\rm polar}.
\end{equation}

where
\begin{equation}
(h^{\ell }_{\alpha\beta})^{\rm axial}=
\begin{bmatrix}
0 & 0 & 0 & h_0 \\
0 & 0 & 0 & h_1 \\
0 & 0 & 0 & 0 \\
h_0 & h_1 & 0 & 0
\end{bmatrix}
\left( \sin\theta \partial_\theta\right) Y^{\ell0}(\theta),  \label{eqn:h_axial}
\end{equation}
and 
\begin{equation}
(h^{\ell }_{\alpha\beta})^{\rm polar}=
\begin{bmatrix}
A\, H_0  & H_1 & 0 & 0 \\
H_1 & H_0/B & 0 & 0 \\
0 & 0 & r^2 K & 0 \\
0 & 0 & 0 & r^2 K \sin^2 \theta
\end{bmatrix}
Y^{\ell 0}(\theta).
\end{equation}
The spatial motion of the fluid is likewise split into axial and polar parts,
\begin{multline}
    \xi^\alpha =(\xi^\alpha)^{\rm axial} + (\xi^\alpha)^{\rm polar} \\= [0,0,0, X (\sin\theta)^{-1} \partial_\theta Y^{\ell0}]  \\  + \left[0,\, W, \, -V \,\partial_\theta, \, 0 \right] Y^{\ell 0}(\theta),
\end{multline}
\subsection{Axial (magnetic) sector}

From Eqs.~\eqref{eq:deltau} and  \eqref{eq:deltak},  in the axial sector, the only non-vanishing components of the Eulerian
perturbations of the fluid four-velocity and of the radial unit vector are \cite{2026PhRvD.114b4028R}
\begin{align}
\delta u^{\varphi}=& \frac{(\sin\theta)^{-1}\partial_\theta Y^{\ell 0}}{\sqrt{A}}\,\partial_t X,\\
\delta k^{\varphi}=& \sqrt{B}(\sin\theta)^{-1}\partial_\theta Y^{\ell 0}\partial_r X .
\end{align}
%


The axial components of the perturbed Einstein equations then read \cite{2026PhRvD.114b4028R}:
\begin{equation}
\begin{split}
    &\frac{B}{2} \left[  \left( \frac{4}{r} - \frac{A'}{A} \right) + \frac{B'}{B} \right] \partial_t h_1 + B \partial_t \partial_r h_1 \\
    &+ \frac{B}{2} \left( \frac{ A'}{A} - \frac{B'}{B} \right) \partial_r h_0 - B \partial_r^2 h_0 \\
    &+ \frac{B}{2} \left( \frac{2 A''}{A} + \frac{A' B'}{AB} - \frac{A'^2}{A^2} \right) h_0 \\
    &+ \frac{ \left( 2 r B' + 2 B + \ell^2 + \ell - 2 \right) }{r^2} h_0 \\&= -16\pi [r^2(\bar{\epsilon} + \bar{P} -\bar{\sigma})\partial_tX+\bar{\epsilon}\,h_0],\label{eqn:E03}
\end{split} 
\end{equation}

\begin{equation}
\begin{split}
    &\frac{2}{r} \partial_t h_0 - \partial_t \partial_r h_0 + \partial_t^2 h_1 + \frac{B ( r A'' + A' )}{r} h_1 \\
    &+ \frac{1}{2} A' B' h_1 - \frac{B A'^2}{2 A} h_1 + \frac{A ( r B' + \ell^2 + \ell - 2 )}{r^2} h_1 \\
    &= 16\pi A ( r^2\bar{\sigma}\,\partial_rX + \bar{P}\, h_1), \label{eqn:E02}
\end{split}
\end{equation}
\begin{equation}\label{eqn:E01}
    \frac{1}{2} (B A' + A B') h_1 + A B \partial_r h_1 - \partial_t h_0 = 0,
\end{equation}
and the local conservation of the energy-momentum tensor,
\begin{equation}
\left(\frac{A'}{2A}-\frac{B'}{2B}+\frac{2}{r}\right)\bar\sigma B S
+\partial_r\big[\bar\sigma B\,S\big]
+\frac{\bar\epsilon+\bar P_\perp}{A}\,\partial_t\mathcal{V}=0 .
\label{eqn:Uaxial}
\end{equation}
where  $\mathcal{V}= h_0+r^{2}\partial_t X$ and  $S = h_1+r^{2}\partial_r X $.

For time-independent perturbations, in particular, the perturbation of the four-velocity vanishes $\delta u^{\varphi} = 0$, and the previous equations reduce to the system presented in Subsec. \ref{sec:magnetic-tidal}.

\subsection{Polar (electric) sector}

Similary, from \eqref{eq:deltau} and  \eqref{eq:deltak},  in the polar sector, the Eulerian
perturbations of the fluid four-velocity and of the radial unit vector are \cite{2026arXiv260907878B}:
\begin{equation}
    (\delta u^\alpha)^{\rm polar} = \frac{1}{\sqrt{A}}\left[ \frac{H_0}{2} , \partial_tW , -\partial_tV\partial_\theta , \, 0 \right] Y^{\ell 0}(\theta),
\end{equation}
\begin{equation}
    (\delta k^\alpha)^{\rm polar} = \sqrt{B}\left[ \frac{H_1}{A}+\frac{\partial_t W}{AB}, \, -\frac{H_2}{2}, \, - \partial_r V\,\partial_\theta , \, 0 \right] Y^{\ell 0}(\theta),
\end{equation}
The polar components of the perturbed Einstein equations  and the local conservation of the energy-momentum tensor are \cite{2026arXiv260907878B}:
\begin{widetext}
\begin{align}
    &B\partial_r H_1 - \partial_t H_0-\partial_t K + \left(\frac{BA'}{A}+B'\right) \frac{H_1}{2} = 16 \pi r^2(\bar{\epsilon}+\bar{P}_\perp)\partial_t V , \label{eq:EEa} \\
    &\partial_t\partial_r K + \left[\frac{BA'}{A}-B'-\frac{\ell(\ell+1)}{2r}\right]\frac{H_1}{r} -\frac{\partial_t H_0}{r} + \left(\frac{1}{r}-\frac{A'}{2A} \right)\partial_t K = 8\pi\left(\eps+\Pb\right)\left(\frac{\partial_tW}{B}+H_1\right), \label{eq:EEb}\\ 
    &\frac{\partial_t H_1}{A} + \partial_r K-\partial_r H_0 - \frac{A'}{A} H_0 = 16 \pi r^2\bar{\sigma} \partial_r V, \label{eq:EEc} \\
    &\partial^2_r K +\left(\frac{3}{r}+\frac{B'}{2B}\right) \partial_r K -\frac{\partial_r H_0}{r} - (\ell^2+\ell-2)\frac{K}{2r^2B} -\left(\frac{B'}{B}+ \frac{\ell(\ell+1)}{2rB} +\frac{1}{r}\right)\frac{H_0}{r}  +\frac{8\pi \delta \epsilon}{B}=0, \label{eq:EEd} \\
    &\frac{\partial^2_t K}{AB} -\left(\frac{1}{r}+\frac{A'}{2A}\right) \partial_r K -2\frac{\partial_t H_1}{rA} +(\ell^2+\ell-2)\frac{K}{2r^2B} +\frac{\partial_r H_0}{r}+\left(\frac{A'}{A} - \frac{\ell(\ell+1)}{2rB} +\frac{1}{r}\right)\frac{H_0}{r} +\frac{8\pi \delta P}{B}=0, \label{eq:EEe}\\
    &\partial_t \delta \epsilon + (\bar{\epsilon}+\bar{P}_\perp) \left[\ell(\ell+1)\partial_t V +\partial_t K+\frac{2\partial_t W}{r}\right] + \frac{d\bar{\epsilon}}{dr}\partial_t W  
    + (\bar{P}+\bar{\epsilon})\left[\frac{\partial_t H_0}{2}+\partial_{tr} W-\left(\frac{A'}{2A} -\frac{4\pi r (\bar{\epsilon}+\bar{P})}{B}\right)\partial_t W\right] = 0, \label{eq:TOVa} \\
    &\partial_r \delta P + \frac{2\delta \sigma}{r} +\bar{\sigma}\partial_r K +\ell (\ell+1) \bar{\sigma}\partial_r V +(\delta P +\delta\epsilon)\frac{A'}{2A} + \left(\bar{P}+\bar{\epsilon}\right)\left(\frac{\partial_t H_1}{A}+\frac{\partial_{tt} W}{AB}-\frac{\partial_r H_0}{2}\right) = 0,\label{eq:TOVb}\\
    &\frac{\delta P_\perp}{r^2B}-\frac{(\bar{P}+\bar{\epsilon})H_0}{2r^2B} - \frac{(\bar{P}_\perp+\bar{\epsilon})\partial_{tt} V}{AB} -\partial_r \left(\bar{\sigma} \partial_r V \right)-\left(\frac{A'}{2A}+\frac{B'}{2B}+\frac{4}{r}\right)\bar{\sigma}\partial_r V = 0. \label{eq:TOVc}
\end{align}
\end{widetext}

\section{Irrotational Branch}\label{app:III}
 This branch is obtained by first setting,
\begin{equation}\delta u_\varphi=0\ \Leftrightarrow\ \cV=0.
\label{eq:A-branches}
\end{equation}
Now, we impose that the perturbations are stationary, so the last condition becomes
\begin{equation}
X=X_0(r)-\frac{h_0(r)}{r^{2}}\,t ,\ 
\delta u^{\varphi}=-\frac{h_0}{r^{2}\sqrt A}\,\Yi\neq0 ,
\label{eq:A-secular}
\end{equation}
which corresponds to a steady circulation, in contrast with the Static Branch which has $\delta u^\varphi=0$.
With $\psi\equiv rh_0'-2h_0$, $S$ in Eq. \eqref{eqn:Uaxial} inherits a secular piece
\begin{equation}
S=S_0-\frac{\psi}{r}\,t ,
\qquad
S_0\equiv h_1+r^{2}X_0',
\end{equation}
and the conservation Eq.~\eqref{eqn:Uaxial} reduces to $\partial_r[\cW\sg BS]=0$ with $\cW=r^{2}\sqrt{A/B}$, which must hold at every $t$. The
$t$-independent and $t$-linear parts of $S$ satisfy it separately,
\begin{equation}
\partial_r\big[r^{2}\sqrt{AB}\,\sg\,S_0\big]=0 ,
\qquad
\partial_r\big[r\sqrt{AB}\,\sg\,\psi\big]=0 .
\end{equation}
Both integration constants vanish by regularity at the centre ($\sg\sim r^{2}$ for Horvat
and Bowers--Liang, $\psi\sim r^{\ell+1}$, $S_0\sim r^{\ell+1}$), so $S_0=0$ and $\psi\equiv0$
wherever $\sg\neq0$, hence throughout the star by continuity, i.e.\ $h_0=c\,r^{2}$.
Substituting $h_0=cr^{2}$ and $\cV=0$ into \eqref{eqn:E03}, every
term containing $A$ or $B'$ cancels identically and becomes,
\begin{equation}
 (\ell - 1)(\ell + 2) c=0,
\end{equation}
 Consequently, $h_0=0$ for $\ell\ge2$, and in our Lie-dragged closure there is no irrotational stationary configuration. Only when $\ell=1$, $h_0=cr^{2}$ survives.

%

\bibliography{apssamp}

\end{document}